\documentclass[prd,superscriptaddress,amsfonts,amssymb,amsmath,showpacs,showkeys,twocolumn]{revtex4-2}
\usepackage{bm}
\usepackage{amsfonts}
\usepackage{latexsym}
\usepackage[utf8]{inputenc}
\usepackage{graphicx}
\usepackage{amsmath}
\usepackage{palatino}
\usepackage{mathpazo}
\usepackage{textcomp}
\usepackage{float}
\usepackage{booktabs}
\usepackage{dcolumn}
\usepackage{multirow}
\usepackage{ragged2e}
\usepackage{hyperref}
\hypersetup{colorlinks,citecolor=blue}
\hypersetup{colorlinks=true,linkcolor=red,filecolor=magenta,urlcolor=blue}
\usepackage{xcolor}
\usepackage{orcidlink}
\usepackage[caption=false]{subfig}
\usepackage{commath}
\def\jnl@style{\it}
\def\aaref@jnl#1{{\jnl@style#1}}
\def\aj{\aaref@jnl{AJ}}
\def\apj{\aaref@jnl{ApJ}}
\def\apjl{\aaref@jnl{ApJ~Lett.}}
\def\apjs{\aaref@jnl{ApJS}}
\def\apss{\aaref@jnl{Ap\&SS}}
\def\aap{\aaref@jnl{A\&A}}
\def\mnras{\aaref@jnl{Mon.~Not.~Roy.~Astron.~Soc.}}
\def\prd{\aaref@jnl{Phys.~Rev.~D}}
\def\prc{\aaref@jnl{Phys.~Rev.~C}}
\def\prl{\aaref@jnl{Phys.~Rev.~Lett.}}
\def\nat{\aaref@jnl{Nature}}
\def\natastron{\aaref@jnl{Nat.~Astron.}}
\def\rpp{\aaref@jnl{Rep.~Prog.~Phys.}}
\def\rmp{\aaref@jnl{Rev.~Mod.~Phys.}}
\def\cqg{\aaref@jnl{Class.~Quantum Grav.}}
\def\grg{\aaref@jnl{Gen.~Relat.~Gravit.}}
\def\lrr{\aaref@jnl{Living Rev.~Rel.}}
\def\jcap{\aaref@jnl{J.~Cosmology Astropart.~Phys.}}
\def\epjc{\aaref@jnl{Eur.~Phys.~J.~C}}
\def\epja{\aaref@jnl{Eur.~Phys.~J.~A}}
\def\plb{\aaref@jnl{Phys.~Lett.~B}}
\def\npb{\aaref@jnl{Nucl.~Phys.~B}}
\def\physrep{\aaref@jnl{Phys.~Rep.}}
\def\science{\aaref@jnl{Science}}
\def\fdp{\aaref@jnl{Fortschr.~Phys.}}
\def\mpla{\aaref@jnl{Mod.~Phys.~Lett.~A}}
\def\pdu{\aaref@jnl{Phys.~Dark Univ.}}

\allowdisplaybreaks[1]

\begin{document}
\title{Spontaneous scalarization and slow rotation of vector MIT quark stars in scalar--tensor gravity}

\author{Safiqul Islam~\orcidlink{0000-0003-1373-4137}}
\thanks{Corresponding author}
\email{sislam@kfu.edu.sa}
\affiliation{Department of Mathematics and Statistics, College of Science,
  King Faisal University, P.O.\ Box 400, Al-Ahsa 31982, Saudi Arabia}

\author{Anirudh Pradhan
\orcidlink{0000-0002-1932-8431}}
\email{pradhan.anirudh@gmail.com}
\affiliation{Centre for Cosmology, Astrophysics and Space Science,
GLA University, Mathura-281\,406, Uttar Pradesh, India}

\author{Javlon~Rayimbaev\orcidlink{0000-0001-9293-1838}}
\email{javlon@astrin.uz}
\affiliation{Institute of Theoretical Physics, National University of Uzbekistan, Tashkent 100174, Uzbekistan}
\affiliation{University of Tashkent for Applied Sciences, Gavhar Str. 1, Tashkent 700127, Uzbekistan}
\affiliation{Tashkent State Technical University, Tashkent 100095, Uzbekistan}

\author{Musrrat Ali
\orcidlink{0000-0002-4837-1850}}
\email{mkasim@kfu.edu.sa}
\affiliation{Department of Mathematics and Statistics, College of Science, King Faisal University, P.O.\ Box 400, Al-Ahsa 31982, Saudi Arabia}

\begin{abstract}
Binary-pulsar bounds on spontaneous scalarization in scalar--tensor gravity are derived from
stellar models with hadronic equations of state. We study how these models change when the compact
stars are self-bound quark stars described by the vector MIT bag model. Working in the
Damour--Esposito-Far\`ese theory, we compute the onset of scalarization, the mass windows in which
GR stars are unstable to it, the scalar charge, the mass--radius relations and, in the
slow-rotation approximation, the moment of inertia for three parameter sets of the model, and
compare them with neutron stars described by the SLy equation of state. The coupling at which
scalarization first becomes possible is nearly the same for all four equations of state,
$\beta_0\simeq-4.35$, but the mass of the GR star at which this happens is higher for the quark
stars, $1.92$--$2.27\,M_\odot$ against $1.72\,M_\odot$ for SLy. For $\alpha_0=0$, a $1.4\,M_\odot$
quark star described by the set with the strongest vector coupling is unstable to scalarization
only for $\beta_0<-5.28$, compared with $\beta_0<-4.67$ for SLy. At moderate coupling a quark star
with a mass near $1.4\,M_\odot$ carries a much smaller scalar charge than a neutron star. At the mass
of PSR~J0737$-$3039A, $\beta_0=-4.8$ and $\alpha_0=-10^{-3}$, the charge of a quark star described by
this set is smaller by a factor of about 17, and at $1.4\,M_\odot$ the increase of the moment of
inertia over general relativity falls from about $1\%$ to below $0.01\%$. The ordering is not
universal: at $1.8\,M_\odot$ and $\beta_0=-5.4$ the charges agree to within 10\% while the moments of
inertia still differ, and close to $2\,M_\odot$ the quark star can carry the larger charge. Bounds on
$\beta_0$ obtained from light pulsars under the assumption of hadronic matter therefore cannot be
transferred directly to a quark-star interpretation of the same objects.

\medskip
\noindent\textit{Keywords:} spontaneous scalarization; scalar--tensor gravity; quark stars; slowly rotating stars
\end{abstract}
\maketitle
\section{Introduction}
\label{sec:intro}

General relativity (GR) agrees with all tests carried out so far in the weak field of the solar
system, and binary pulsars and gravitational-wave observations now test it in the strong-field
regime as well \cite{Will:2014confrontation,Freire:2024gravity}. Scalar--tensor theories, in which gravity is mediated by a
scalar field in addition to the metric, are a widely studied class of alternatives
\cite{Doneva:2024spontaneous,Damour:1992tensormultiscalar}. In the class introduced by Damour and Esposito-Far\`ese (DEF), the scalar
field couples to matter through a function $A(\varphi)$ that is characterized by two parameters,
$\alpha_0$ and $\beta_0$ \cite{Damour:1993nonperturbative,Damour:1996tensorscalar}. Solar-system experiments constrain
$\alpha_0$ tightly \cite{Bertotti:2003test}. For sufficiently negative $\beta_0$, however, a neutron
star can develop a large scalar field even when $\alpha_0$ is very small, an effect known as
spontaneous scalarization \cite{Damour:1993nonperturbative}. Compact stars therefore test the theory in a regime
that the solar system does not reach.

A scalarized pulsar carries a scalar charge. In a binary whose companion has a different charge,
the orbit loses energy through dipolar scalar radiation in addition to the quadrupolar
gravitational radiation of GR. The orbital decay observed in pulsar--white-dwarf binaries agrees
with GR, and this agreement has been used to restrict $\beta_0$ to values close to the onset of
scalarization \cite{Freire:2012relativistic,Antoniadis:2013massive,Shao:2017constraining,Zhao:2022closing}. The bounds rely on the scalar charge as a function
of the pulsar mass, which is obtained from stellar models with an assumed equation of state. In
the published analyses this is a hadronic equation of state, so the bounds rest on the assumption
that the pulsars are neutron stars.

According to the strange-matter hypothesis, matter made of up, down and strange quarks may be the
true ground state of strongly interacting matter \cite{Bodmer:1971collapsed,Witten:1984cosmica}. If this
is the case, some compact objects could be self-bound strange quark stars rather than neutron stars
\cite{Alcock:1986strangea,Haensel:1986qb}. Such stars are held together by the strong interaction as
well as by gravity, end at a finite surface density, and follow a mass--radius relation in which
the radius grows with the mass over most of the sequence. Several compact objects have been
discussed as quark-star candidates, among them the light compact object in HESS~J1731$-$347
\cite{Doroshenko:2022strangely,Horvath:2023light,DiClemente:2024compact,Ju:2025hess}. We describe the quark matter with the vector MIT bag model
(vMIT), which adds a repulsive vector interaction between the quarks to the original bag
model \cite{Chodos:1974new,Gomes:2019constraining,Klahn:2015vector,Lopes:2021modified,Lopes:2025oscillatory}. The vector interaction stiffens the equation of state, and
with suitable parameters the model supports maximum masses above $2\,M_\odot$ while satisfying the
stability conditions of strange matter \cite{Gomes:2019constraining,Klahn:2015vector,Lopes:2021modified,Lopes:2025oscillatory}. The model has also been applied to strange
quark stars \cite{Albino:2021tidala,DaSilva:2024bayesian,Lugones:2025scaling,Wadhwa:2025strange,Ju:2026constraining},
to the quark cores of hybrid stars
\cite{Ju:2021hadronquark,Lugones:2021vector,Sen:2024hadronquark,Ju:2025effects,Kopp:2026bayesian},
and to stars admixed with dark matter \cite{Sen:2022vector,Lenzi:2023dark,Jyothilakshmi:2025effects}.

Scalarization depends on the matter through the trace of the stress--energy tensor, which sources
the scalar field, and through the compactness of the star. Self-bound stars differ from neutron
stars in both respects, so their scalarization need not follow that of neutron stars. Quark stars
in scalar--tensor theories have been studied before. Altaha Motahar
\textit{et al.}~\cite{AltahaMotahar:2017ijw} computed static and slowly rotating stars for fourteen
equations of state, two of them of pure quark matter, at $\alpha_0=0$ and $\beta_0=-4.5$ and
$-4.8$. They found that the critical coupling varies only between $-4.348$ and $-4.343$ across
nearly all of their sample, that the scalar charge of the quark stars is shifted to higher
compactness than that of the hadronic and hybrid stars, and that scalarization changes the
relation between the normalized moment of inertia, $I/(MR^2)$ or $I/M^3$, and the compactness only
slightly. Staykov \textit{et al.}~\cite{Staykov:2016mbt} included two strange-star models in a study
of the same relations at $\beta_0=-4.5$, and Mehraeen Nazdik and Rezaei \cite{Nazdik:2026strange}
showed how the parameters of bag models in the normal, CFL and CFLm phases move the onset density
and the scalar charge of strange stars at $\alpha_0=0$; their dimensional charge corresponds to
$-m_A\alpha_A$ in geometric units, and their onset density to the lower edge of the windows
considered here.

The present work differs from these studies in three respects. It uses the vMIT model, in which
the vector repulsion and the bag constant set the stiffness; it compares both edges of the mass
windows in which GR stars are unstable to scalarization with the measured masses of binary
pulsars; and it evaluates the scalar charge and the moment of inertia at a nonzero $\alpha_0$ and
at the masses of specific pulsars. The moment of inertia is of interest because relativistic
spin--orbit coupling in the double pulsar PSR~J0737$-$3039 may allow a measurement of the moment of
inertia of pulsar A \cite{Lattimer:2005constraininga,Bejger:2005constraints}. We compute it in the
slow-rotation approximation \cite{Hartle:1967slowly}, extended to scalar--tensor theory
\cite{Damour:1996tensorscalar,Pani:2014slowly}.

In this paper we study spontaneous scalarization and slow rotation of vMIT quark stars in DEF
gravity and compare them with neutron stars described by the SLy equation of state
\cite{Douchin:2001unifieda}. For three vMIT parameter sets we determine the critical coupling and
the mass windows in which GR stars are unstable to scalarization, the scalar charge, the
mass--radius relations and the moment of inertia, and we compare the windows with the measured
masses of eight binary pulsars. We find that the coupling at which scalarization first becomes
possible is nearly the same for all four equations of state, whereas the mass at which it sets in
is higher for the self-bound stars by $0.2$--$0.55\,M_\odot$; at a fixed coupling the lower edge of
the window is shifted by less, by $0.09$--$0.34\,M_\odot$ at $\beta_0=-4.8$. For stars near
$1.4\,M_\odot$ and moderate coupling this shift reduces both the scalar charge and the change of the
moment of inertia of a self-bound star of given mass, so that binary-pulsar bounds on $\beta_0$
derived for neutron stars cannot be transferred directly to a quark-star interpretation of the same
pulsars. These results refer to the three vMIT parameter sets and the single hadronic equation of
state considered here.

The paper is organized as follows. Section~\ref{sec:theory} summarizes the theory, the equations
for slowly rotating stars and the conditions for the onset of scalarization and for radial
stability, and Sec.~\ref{sec:method} describes the equations of state and the numerical setup.
Section~\ref{sec:results} presents the results for the onset of scalarization, the scalar charge,
the mass--radius relations and the moment of inertia. Section~\ref{sec:discussion} discusses the
implications for binary pulsars, and Sec.~\ref{sec:conclusions} contains our conclusions.
\section{Scalar--tensor theory and slowly rotating stars}
\label{sec:theory}

\subsection{Damour--Esposito-Far\`ese gravity}
\label{sec:def}

We consider the class of scalar--tensor theories in which gravity is mediated by a massless
scalar field $\varphi$ in addition to the metric, and in which the scalar couples universally to
matter through a single coupling function $A(\varphi)$ \cite{Damour:1992tensormultiscalar,Damour:1993nonperturbative,Damour:1996tensorscalar}.
In the Einstein frame the action reads
\begin{align}
  S={}&\frac{c^4}{16\pi G_*}\int\frac{d^4x}{c}\,\sqrt{-g_*}\,\Big(R_*-2g_*^{\mu\nu}\partial_\mu\varphi\,
    \partial_\nu\varphi\Big)\nonumber\\
  &+S_m\big[\psi_m;\,\tilde g_{\mu\nu}\big],\qquad \tilde g_{\mu\nu}=A^2(\varphi)\,g^*_{\mu\nu},
  \label{eq:action}
\end{align}
where $G_*$ is a bare gravitational constant and $R_*$ is the curvature scalar of the Einstein
metric $g^*_{\mu\nu}$, which describes the spin-2 excitations; we use the signature $(-,+,+,+)$,
with $x^0=ct$ \cite{Damour:1996tensorscalar}.
The matter fields $\psi_m$ couple only to the physical, or Jordan-frame, metric
$\tilde g_{\mu\nu}$. It is this metric that laboratory clocks and rods measure, and it is with
respect to it that the equation of state is defined. Varying the action gives
\begin{align}
  G^*_{\mu\nu}&=\frac{8\pi G_*}{c^4}\,T^*_{\mu\nu}
     +2\Big(\partial_\mu\varphi\,\partial_\nu\varphi
     -\tfrac12g^*_{\mu\nu}\,g_*^{\alpha\beta}\partial_\alpha\varphi\,\partial_\beta\varphi\Big),
     \label{eq:fieldeq}\\
  \Box_*\varphi&=-\frac{4\pi G_*}{c^4}\,\alpha(\varphi)\,T_*,
  \qquad \alpha(\varphi)\equiv\frac{d\ln A}{d\varphi},\label{eq:scalareq}
\end{align}
where $T^{\mu\nu}_*$ is the matter stress--energy tensor in Einstein units. It is related to the
physical one by $T^{*\mu}{}_{\nu}=A^4(\varphi)\,\tilde T^{\mu}{}_{\nu}$, and for a perfect fluid
with energy density $\varepsilon$ and pressure $p$, measured in the physical frame, its trace is
$T_*=A^4(\varphi)\,(3p-\varepsilon)$; in this signature $\varepsilon-3p>0$ means a negative trace,
and below we refer to the sign of $\varepsilon-3p$ directly. As Eq.~(\ref{eq:scalareq}) shows, $\alpha(\varphi)$ measures
the strength of the coupling between the scalar field and matter.

We adopt the coupling function
\begin{equation}
  A(\varphi)=e^{\alpha_0\varphi+\beta_0\varphi^2/2},\qquad\alpha(\varphi)=\alpha_0+\beta_0\varphi ,
  \label{eq:coupling}
\end{equation}
and set the asymptotic value of the scalar field to $\varphi_\infty=0$, so that
$A(\varphi_\infty)=1$, $\alpha_0=\alpha(\varphi_\infty)$ and $\beta_0=d\alpha/d\varphi$ at
$\varphi_\infty$. All weak-field deviations from GR vanish with $\alpha_0$ at least as fast as
$\alpha_0^2$; at first post-Newtonian order, for instance, the Eddington parameters are
\cite{Damour:1993nonperturbative,Damour:1996tensorscalar}
\begin{equation}
  \gamma_{\rm Edd}-1=-\frac{2\alpha_0^2}{1+\alpha_0^2},\qquad
  \beta_{\rm Edd}-1=\frac{\beta_0\alpha_0^2}{2(1+\alpha_0^2)^2}.
  \label{eq:PPN}
\end{equation}
Solar-system experiments therefore constrain $\alpha_0$ tightly \cite{Bertotti:2003test}, but leave
$\beta_0$ essentially free. In compact stars the situation is different: for sufficiently negative
$\beta_0$ a neutron star can develop a strong scalar field even when $\alpha_0$ vanishes, through a
nonperturbative effect that Damour and Esposito-Far\`ese named spontaneous scalarization, a scalar
analogue of ferromagnetism \cite{Damour:1993nonperturbative,Damour:1996tensorscalar}. A nonzero $\alpha_0$ plays the role
of an external field: it smooths the transition and selects the sign of the scalar field that
develops in the star. Binary-pulsar observations are sensitive to these strong-field effects even
where the theory is indistinguishable from GR in the solar system, and for hadronic equations of
state they confine $\beta_0$ to values close to the onset of scalarization
\cite{Damour:1996tensorscalar,Freire:2012relativistic,Shao:2017constraining,Zhao:2022closing}.

\subsection{Slowly rotating stars}
\label{sec:slowrot}

We treat rotation to first order in the stellar angular velocity $\Omega$, following Hartle
\cite{Hartle:1967slowly}. At this order the Einstein-frame metric can be written as
\begin{align}
  ds_*^2={}&-e^{\nu}c^2dt^2+\Big(1-\frac{2\mu}{r}\Big)^{-1}dr^2\nonumber\\
   &+r^2\Big[d\theta^2+\sin^2\theta\,\big(d\phi-\omega\,dt\big)^2\Big],
  \label{eq:metric}
\end{align}
where $\mu(r)$ is the mass function, in units of length, and $\omega(r)$ is the angular velocity of
the local inertial frames; the term of order $\omega^2$ that arises on expanding the square is
of second order in $\Omega$ and is discarded. Since the scalar field does not couple linearly to the rotation, it
remains spherically symmetric at this order, and by axisymmetry it gives no explicit source term in the mixed $t\phi$ component of the field equations \cite{Damour:1996tensorscalar}. The frame dragging is therefore
governed by Hartle's equation with the Einstein-frame matter variables as source; the scalar
field enters it only through the metric functions, which gives the term proportional to
$r\psi^2$ in Eq.~(\ref{eq:omega}) below. It is
convenient to work with $\bar\omega\equiv\Omega-\omega$, the angular velocity of the fluid relative
to the local inertial frames. With $\kappa\equiv4\pi G_*/c^4$ and $\psi\equiv d\varphi/dr$, the
structure equations take the form \cite{Damour:1996tensorscalar}
\begin{align}
  \mu'&=\kappa r^2A^4\varepsilon+\tfrac12r(r-2\mu)\,\psi^2,\label{eq:mu}\\
  \nu'&=\frac{2\kappa r^2A^4p}{r-2\mu}+r\psi^2+\frac{2\mu}{r(r-2\mu)},\label{eq:nu}\\
  \psi'&=\frac{\kappa rA^4}{r-2\mu}\Big[\alpha(\varphi)\,(\varepsilon-3p)+r\psi\,(\varepsilon-p)\Big]
     -\frac{2(r-\mu)}{r(r-2\mu)}\,\psi,\label{eq:psi}\\
  p'&=-(\varepsilon+p)\Big[\tfrac12\nu'+\alpha(\varphi)\,\psi\Big],\label{eq:tov}\\
  \bar\omega''&=\frac{\kappa r^2A^4(\varepsilon+p)}{r-2\mu}\Big(\bar\omega'+\frac{4\bar\omega}{r}\Big)
     +\Big(r\psi^2-\frac4r\Big)\bar\omega',\label{eq:omega}
\end{align}
where a prime denotes $d/dr$ and $A$ and $\alpha$ are evaluated at $\varphi(r)$. For
$\alpha_0=0$ and $\varphi\equiv0$ they reduce to the Tolman--Oppenheimer--Volkoff equations and to Hartle's
frame-dragging equation. Because Eq.~(\ref{eq:omega}) is linear and homogeneous in $\bar\omega$,
the normalization of $\bar\omega$ at the centre is arbitrary, and all slowly rotating
configurations with the same static background follow from a single solution by rescaling
\cite{Pani:2014slowly}. The equilibrium is thus fixed by the central pressure $p_c$ and the
central value $\varphi_c$ of the scalar field. Regularity at the centre requires $\psi$ and
$\bar\omega'$ to vanish there, and the star ends at the radius $R_E$ where the pressure vanishes;
for the self-bound quark stars the energy density remains finite at this point.

Outside the star the field equations admit an exact solution \cite{Damour:1993nonperturbative,Damour:1996tensorscalar}.
Matching it to the interior at $r=R_E$ gives the global quantities of the star, which appear in
the asymptotic behaviour of the fields,
\begin{equation}
  \varphi\simeq\varphi_\infty-\frac{G_*m_A\alpha_A}{c^2r},\qquad
  \bar\omega\simeq\Omega-\frac{2G_*J_A}{c^2r^3}.
  \label{eq:asymptotics}
\end{equation}
Here $m_A$ is the Einstein-frame mass of star $A$, $J_A$ its angular momentum, and
\begin{equation}
  \alpha_A\equiv\frac{\partial\ln m_A}{\partial\varphi_\infty}
  \label{eq:alphaA}
\end{equation}
its effective scalar coupling, or scalar charge, the derivative being taken at fixed baryonic
mass and fixed coupling function $A(\varphi)$. The quantity
$\alpha_A$ is the strong-field counterpart of $\alpha_0$, to which it reduces when self-gravity is
negligible, and it is the quantity that governs scalar radiation and the modification of the
orbital dynamics in binary pulsars \cite{Damour:1996tensorscalar}. The condition $\varphi_\infty=0$ fixes
$\varphi_c$ for each $p_c$ on the branch selected in Sec.~\ref{sec:numerics}. The moment of inertia is defined by
\begin{equation}
  I_A=\frac{J_A}{\Omega},
  \label{eq:IA}
\end{equation}
and at first order in rotation it is independent of $\Omega$.

Since the scalar field and the two metrics are related by a conformal factor, some stellar
quantities depend on the frame in which they are measured and others do not. The fluid four-velocity
transforms as $u^\mu=A\,\tilde u^\mu$, so the angular velocity $\Omega=u^\phi/u^t$ is the same in
both frames \cite{Pani:2014slowly}; so is $J_A$, which is read off $g_{t\phi}$ at infinity where
$A(\varphi_\infty)=1$. The moment of inertia is therefore frame-independent. The physical radius,
in contrast, is $R_J=A(\varphi_s)\,R_E$, with $\varphi_s$ the surface value of the scalar field,
and the masses read off the Jordan-frame metric differ from $m_A$. Since
$A^2=1-2\alpha_0\alpha_AG_*m_A/(c^2r)+O(r^{-2})$, the $1/r$ term of the temporal component of
$\tilde g_{\mu\nu}$ corresponds to the mass $m_A(1+\alpha_0\alpha_A)$ and that of the spatial
components to $m_A(1-\alpha_0\alpha_A)$, while a distant test body in Keplerian orbit, with
Newton's constant $G_N=G_*(1+\alpha_0^2)$, measures $m_A(1+\alpha_0\alpha_A)/(1+\alpha_0^2)$
\cite{Damour:1996tensorscalar,Pani:2014slowly}. For $|\alpha_0|\le3\times10^{-3}$ these masses
differ from $m_A$ by less than $1.6\times10^{-3}$ in relative terms, the largest difference
occurring for A3 at $\beta_0=-5.4$ and $\alpha_0=-3\times10^{-3}$, where
$|\alpha_0\alpha_A|=1.57\times10^{-3}$. We quote $m_A$, the mass that enters the timing formulas of
binary pulsars in the theory \cite{Damour:1996tensorscalar}; none of these masses is the mass
obtained from a fit of timing data within GR. Radii are given as $R_J$.

\subsection{Onset of scalarization and radial stability}
\label{sec:onset_theory}
\label{sec:stability}

For $\alpha_0=0$ the scalar equation admits the trivial solution $\varphi\equiv0$, so every GR
star is also a solution of the theory. Whether it is stable against the growth of a scalar field
follows from the linearization of Eq.~(\ref{eq:psi}) about the GR background. Writing
$\alpha=\beta_0\,\delta\varphi$, one finds
\begin{align}
  \delta\varphi''={}&\frac{\kappa r}{r-2\mu}\Big[\beta_0\,(\varepsilon-3p)\,\delta\varphi
    +r(\varepsilon-p)\,\delta\varphi'\Big]\nonumber\\
  &-\frac{2(r-\mu)}{r(r-2\mu)}\,\delta\varphi' .
  \label{eq:linear}
\end{align}
A scalarized solution branches off the GR star of central pressure $p_c$ when the regular solution
of Eq.~(\ref{eq:linear}) also vanishes at infinity. We denote by $\beta_{\rm crit}(p_c)$ the least
negative value of $\beta_0$ for which this happens. For $\beta_0<\beta_{\rm crit}(p_c)$ the GR star
is unstable to scalarization, and for $\alpha_0\neq0$ the sharp branching turns into a smooth but
rapid growth of $\alpha_A$ with the mass of the star \cite{Damour:1996tensorscalar}.

Equation~(\ref{eq:linear}) also shows that, for $\beta_0<0$, matter drives scalarization only
where $\varepsilon-3p>0$. In the vMIT model the vector interaction contributes equally to
$\varepsilon$ and $p$, so that $\varepsilon-3p$ can become negative at high density, as it also
does in SLy. This happens only near the maximum mass of a sequence; in the stars at the
onset of scalarization $\varepsilon-3p$ is positive throughout (Sec.~\ref{sec:eos}).

Once a star is scalarized, its radial stability has to be assigned along the scalarized
sequences themselves. We do this with the turning-point criterion
\cite{Bardeen:1966catalogue,Harada:1997stability,Harada:1998neutron}, applied to sequences
with $\alpha_0\neq0$ and fixed $\varphi_\infty=0$, parametrized by the central pressure, on the
branch with $\varphi_c>0$ (Sec.~\ref{sec:numerics}). Where such a sequence is a regular
one-parameter family of equilibria, a radial mode can change from stable to unstable, or back,
only where the mass passes through an extremum, $dm_A/dp_c=0$; by the first law the baryonic mass
has an extremum at the same point \cite{Harada:1998neutron}. Whether a mode is lost or regained
there follows from the sense in which the sequence turns in the mass--radius plane, and at every
turning point of our sequences this sense agrees with the rule that, for increasing $p_c$, a mode
is lost at a maximum and regained at a minimum of $m_A$. Starting from the stable low-mass stars,
this determines the number of unstable radial modes along each sequence. The rule does not apply
at $\alpha_0=0$, where the scalarized family branches off the GR family at the zero mode of
Eq.~(\ref{eq:linear}) without an extremum of the GR mass; there the onset is described by the
linear analysis above. Since we do not compute the radial oscillation frequencies, ``stable'' in
this paper means stable according to the turning-point criterion, which identifies where
stability changes but does not decide between different equilibria of the same mass.
\section{Equations of state and numerical setup}
\label{sec:method}

\subsection{Vector MIT bag model}
\label{sec:eos}

Strange quark matter, made of deconfined up, down and strange quarks, may be the true ground
state of strongly interacting matter \cite{Bodmer:1971collapsed,Witten:1984cosmica}. If this is the case,
stars made entirely of such matter are self-bound: they are held together by the strong
interaction as well as by gravity, and they end at a sharp surface where the pressure vanishes
at a finite density \cite{Alcock:1986strangea,Haensel:1986qb}. The simplest description of strange
matter is the MIT bag model \cite{Chodos:1974new,farhiStrangeMatter1984}, but in its original form it
does not support stars as massive as the two-solar-mass pulsars. A repulsive vector interaction
between the quarks, introduced in analogy with quantum hadrodynamics \cite{Serot:1997recent},
stiffens the equation of state enough to remove this difficulty \cite{Klahn:2015vector,Gomes:2019constraining}.
We use the resulting vector MIT bag (vMIT) model in the thermodynamically consistent formulation
of Lopes \textit{et al.}~\cite{Lopes:2021modified,Lopes:2021modifieda}, with the parameter sets of
Ref.~\cite{Lopes:2025oscillatory}.

The Lagrangian density is $\mathcal{L}=\mathcal{L}_{\rm MIT}+\mathcal{L}_V$, where
\begin{align}
  \mathcal{L}_{\rm MIT}&=\Big[\sum_i\bar\psi_i\big(i\gamma^\mu\partial_\mu-m_i\big)\psi_i-B\Big]
     \Theta(\bar\psi\psi),\label{eq:LMIT}\\
  \mathcal{L}_{V}&=-\sum_i g_{iV}\,\bar\psi_i\gamma^\mu V_\mu\psi_i\,\Theta(\bar\psi\psi)
     +\tfrac12m_V^2V_\mu V^\mu.\label{eq:LV}
\end{align}
In this subsection we use natural units and, as is customary for the matter Lagrangian, the
signature $(+,-,-,-)$, so that $V_\mu V^\mu=V_0^2$ for a purely temporal field; with this sign
convention the vector field raises the single-particle energies. The bag constant and the vector
mass term appear once, outside the sum over flavours.
Here $\psi_i$ is the field of the quark of flavour $i=u,d,s$ and current mass $m_i$, $B$ is the
bag constant, and the step function $\Theta$ confines the quarks to the bag. The repulsion is
carried by a vector field $V_\mu$ of mass $m_V$, which couples to the quarks with strengths
$g_{iV}$, the up and down quarks sharing the same coupling. In the mean-field approximation only
the time component $V_0$ of the vector field survives. The energy of a quark with momentum $k$
is then shifted by the vector potential, $E_i(k)=\sqrt{k^2+m_i^2}+g_{iV}V_0$, and $V_0$ is fixed
by the quark number densities $n_i=k_{F,i}^3/\pi^2$,
\begin{equation}
  m_V^2V_0=\sum_ig_{iV}\,n_i ,
  \label{eq:V0}
\end{equation}
where $k_{F,i}$ is the Fermi momentum of flavour $i$. At zero temperature the quark chemical
potential is the energy at the Fermi surface, $\mu_i=E_i(k_{F,i})$. The energy density and the
pressure follow as
\begin{align}
  \varepsilon&=\sum_i\frac{\gamma_i}{2\pi^2}\int_0^{k_{F,i}}E_i(k)\,k^2\,dk
     +B-\tfrac12m_V^2V_0^2+\varepsilon_e,\label{eq:eps}\\
  p&=\sum_j\mu_jn_j-\varepsilon,\label{eq:p}
\end{align}
where $\gamma_i=6$ counts the colour and spin states, $\varepsilon_e$ is the energy density of
the electrons, and the sum in Eq.~(\ref{eq:p}) runs over quarks and electrons. Since the vector
potential is already contained in $E_i$, the term $-\tfrac12m_V^2V_0^2$ leaves a net vector-field
energy $+\tfrac12m_V^2V_0^2$; as emphasized in Ref.~\cite{Lopes:2025oscillatory}, this term is
needed for the model to be thermodynamically consistent. The electrons, treated as a free Fermi
gas, allow stellar matter to be electrically neutral and in $\beta$ equilibrium,
\begin{equation}
  \tfrac23n_u-\tfrac13n_d-\tfrac13n_s-n_e=0,\qquad \mu_d=\mu_s=\mu_u+\mu_e .
  \label{eq:beta}
\end{equation}
Some versions of the model also include a self-interaction of the vector field
\cite{Furnstahl:1997chiral,Issifu:2026rotational}, which we do not consider here.

The vector interaction enters the equation of state only through the two combinations
\begin{equation}
  G_V=\left(\frac{g_{uV}}{m_V}\right)^2,\qquad X_V=\frac{g_{sV}}{g_{uV}}.
  \label{eq:GVXV}
\end{equation}
$G_V$ sets the overall strength of the repulsion and therefore the stiffness of the equation of
state at high density, while $X_V$ measures the coupling of the strange quark relative to the
light quarks \cite{Lopes:2021modified}. Following Ref.~\cite{Lopes:2025oscillatory}, we take
$m_u=m_d=4$\,MeV, $m_s=95$\,MeV and a universal coupling, $X_V=1$, and we consider three parameter
sets, which we label A1, A2 and A3, with $G_V=0.18$, $0.24$ and $0.30\,\mathrm{fm}^2$ and
$B^{1/4}=150$, $145$ and $140$\,MeV, respectively. All three satisfy the Bodmer--Witten
conditions: at zero pressure the energy per baryon of three-flavour matter lies below that of
${}^{56}$Fe, $E/A<930$\,MeV, while that of two-flavour matter lies above it
\cite{Lopes:2021modified}. With the baryon density $n_B=(n_u+n_d+n_s)/3$, the energy per
baryon at zero pressure equals the baryon chemical potential $\mu_B=\mu_u+2\mu_d$; including the
electrons, it is $924.55$, $905.20$ and $883.40$\,MeV for three-flavour matter and $1007.28$,
$982.83$ and $956.17$\,MeV for two-flavour matter, for A1, A2 and A3. These conditions establish
absolute stability relative to nuclei. Independently of them, the bag constant makes the pressure vanish at a finite energy density, which marks
the surface of the star, $\varepsilon_s=250.65$, $215.51$ and $185.18\,\mathrm{MeV\,fm^{-3}}$
for A1, A2 and A3. Along this sequence the vector repulsion grows and the bag constant decreases,
so the equation of state becomes stiffer and the GR maximum mass rises from $2.16\,M_\odot$ for A1
to $2.60\,M_\odot$ for A3 (Table~\ref{tab:onset}). The trace $\varepsilon-3p$, which sources
the scalar field (Sec.~\ref{sec:theory}), becomes negative above $p=374$, $290$ and
$233\,\mathrm{MeV\,fm^{-3}}$ for A1, A2 and A3 (above $328\,\mathrm{MeV\,fm^{-3}}$ for SLy). These values
are reached only close to the maximum mass of a sequence: by the GR stars nearest the maximum
mass, with central pressures up to $380$, $333$ and $291\,\mathrm{MeV\,fm^{-3}}$, and by stars near
the maxima of weakly scalarized sequences, such as A2 at $\beta_0=-4.4$ and $\alpha_0=-10^{-3}$. In
their innermost core the matter works against scalarization rather than for it. The stars at the onset of scalarization
(Sec.~\ref{sec:onset}), with central pressures of $131$, $110$ and $93\,\mathrm{MeV\,fm^{-3}}$, and
the vMIT stars at the scalarized maxima of Table~\ref{tab:mmax}, including the $2.91\,M_\odot$ A3
star, have $\varepsilon-3p>0$ throughout.

\subsection{Hadronic equation of state}
\label{sec:sly}

To compare the quark stars with ordinary neutron stars we use the SLy equation of state of
Douchin and Haensel \cite{Douchin:2001unifieda}, which describes the crust and the core in a unified way.
In contrast to the quark stars, SLy stars are bound by gravity alone, and their density falls
continuously towards the surface. All four equations of state are used in tabulated form and
interpolated with a cubic spline of $\ln\varepsilon$ as a function of $\ln p$, the number density
following from the first law of thermodynamics, $d\ln n_B=d\varepsilon/(\varepsilon+p)$. This fixes
$n_B$ up to a constant factor, which cancels in the scalar charge, a derivative at fixed baryon
number, and in the location of the extrema of the baryonic mass. We place the surface of each star where the
pressure has dropped to $10^{-13}$ of its central value; for SLy this leaves out the outermost
2--6\,m of the crust, and we therefore quote SLy radii to $0.01$\,km. The self-bound stars have a
sharp surface and are not affected.

\subsection{Numerical setup}
\label{sec:numerics}

We solve the structure and frame-dragging equations of Sec.~\ref{sec:theory} with the public
code \textsc{StructureSolver.jl} \cite{Batrakov:2026StructureSolver}, integrating outwards from the centre
and matching the interior to the exterior solution of DEF gravity at the surface
\cite{Damour:1993nonperturbative,Damour:1996tensorscalar}. The matching gives the mass $m_A$, the scalar charge
$\alpha_A$, the asymptotic value $\varphi_\infty$ of the scalar field and the angular momentum
$J_A$, from which $I_A=J_A/\Omega$. The central value of the scalar field is fixed by the
requirement $\varphi_\infty=0$. For $\alpha_0\neq0$ this condition can have more than one
solution. Besides the scalarized solution, on which the field grows in the direction set by
$\alpha_0$ ($\varphi_c>0$ for the negative values of $\alpha_0$ used here), there are solutions
with the opposite sign of $\varphi_c$ and solutions that stay close to GR. Following the usual
practice for neutron stars \cite{Damour:1996tensorscalar}, we present only the branch with
$\varphi_c>0$, including the part of it on which the star is only weakly scalarized.

We construct sequences of stars for $\alpha_0=-10^{-4}$, $-10^{-3}$ and $-3\times10^{-3}$, the
last of which lies close to the solar-system bound \cite{Bertotti:2003test}, and for eleven values of
$\beta_0$, $-4.0$, $-4.2$, $-4.4$, $-4.6$, $-4.8$, $-4.9$, $-5.0$, $-5.1$, $-5.2$, $-5.3$ and $-5.4$.
Each sequence is parametrized by the central pressure, and its radial stability is assigned at the
turning points of the mass (Sec.~\ref{sec:stability}), which we locate by bracketing the extrema
of $m_A$ along the sequence and refining them in $\ln p_c$. Figures~\ref{fig:alphaA}--\ref{fig:inertia}
show the sequences for $\alpha_0=-10^{-3}$. For $\alpha_0=0$ we determine the windows of
Sec.~\ref{sec:onset} directly from the linearized scalar equation, Eq.~(\ref{eq:linear}), on the
GR background. For every GR star we compute the critical coupling $\beta_{\rm crit}$ at which a
nontrivial scalar solution with $\varphi_\infty=0$ first appears, and we follow the window edges
in steps of $0.01$ in $\beta_0$, which sets the resolution of the couplings quoted for the edges,
such as $\beta_0^{\rm top}$ in Table~\ref{tab:onset}.

For the gravitational constant we use $G_*=6.67408\times10^{-8}\,\mathrm{cm^3\,g^{-1}\,s^{-2}}$,
together with $G_*M_\odot=1.3271244\times10^{26}\,\mathrm{cm^3\,s^{-2}}$; since $|\alpha_0|$ is small,
$G_*$ coincides with the measured Newtonian constant to better than $10^{-5}$.
\section{Results}\label{sec:results}
\subsection{Onset of scalarization}
\label{sec:onset}

\begin{figure*}[t]
  \centering
  \includegraphics[width=\textwidth]{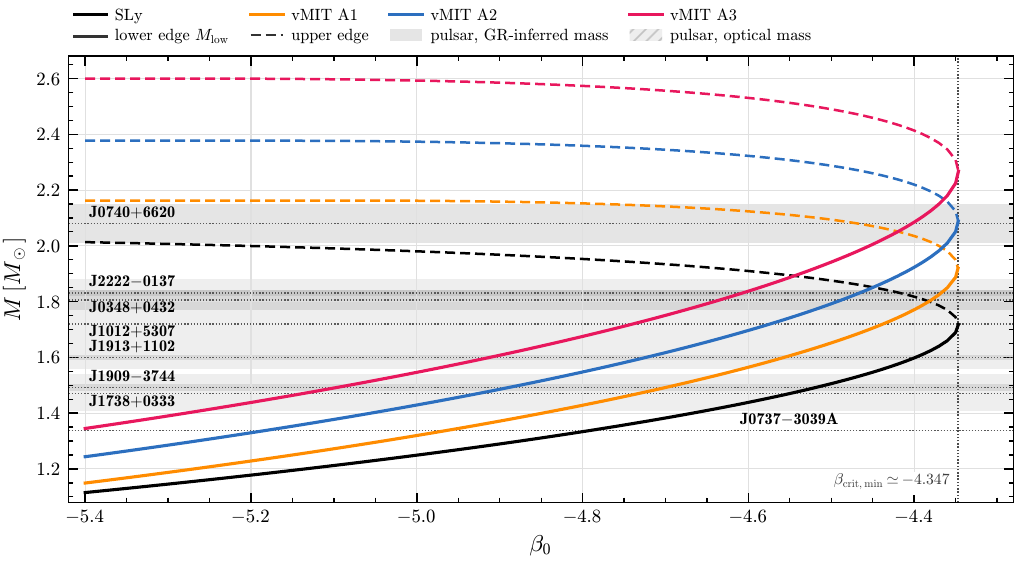}
  \caption{Scalar-instability windows of GR stars for $\alpha_0=0$ as functions of $\beta_0$, for SLy (black)
  and the vMIT sets A1 (orange), A2 (blue) and A3 (crimson). For each $\beta_0$, GR stars with
  masses between the lower edge $M_{\rm low}$ (solid) and the upper edge (dashed) are unstable
  to scalarization; the upper edge is the heaviest radially stable GR star inside the window, and it is
  the GR maximum mass wherever the window extends that far. The edges
  of each window meet at the threshold $\max_{p_c}\beta_{\rm crit}(p_c)\simeq-4.347$, taken over
  the radially stable GR stars (dotted vertical line, labelled $\beta_{\rm crit,min}$ because it is the critical
  coupling of smallest magnitude).
  Horizontal bands give the masses of eight pulsars with their 68\% intervals (central values
  dotted): solid grey for masses inferred from relativistic timing within GR, hatched for masses
  from optical spectroscopy of the companion. The masses on the vertical axis are those of the
  GR stars.}
  \label{fig:windows}
\end{figure*}

For $\alpha_0=0$ and a given $\beta_0$, the GR stars with $\beta_{\rm crit}(p_c)>\beta_0$ are
unstable to scalarization (Sec.~\ref{sec:onset_theory}). They form a window in mass, which we
call the scalar-instability window of the GR stars, or simply the window. Its lower edge is
$M_{\rm low}$, and its upper edge, $M_{\rm top}$, is the heaviest radially stable GR star inside it,
which coincides with the GR maximum mass once the window extends that far. Both edges are GR
masses. They tell us which GR stars are unstable to scalarization, not which masses scalarized
equilibria can reach; for SLy at $\beta_0=-4.8$, for instance, the scalarized sequence with
$\alpha_0=-10^{-4}$ reaches $1.979\,M_\odot$, above $M_{\rm top}=1.953\,M_\odot$. Figure~\ref{fig:windows}
shows the windows for the four equations of state, and Table~\ref{tab:windows} lists their edges
at selected couplings.

The four equations of state reach the onset of scalarization at nearly the same coupling,
$\beta_0\simeq-4.347$, but at quite different masses (Fig.~\ref{fig:windows} and
Table~\ref{tab:onset}). The window opens at $1.72\,M_\odot$ for SLy and at $1.92$, $2.09$ and
$2.27\,M_\odot$ for A1, A2 and A3, so a self-bound star must be markedly heavier than a hadronic
one before its GR configuration becomes unstable to scalarization. The threshold itself, the
smallest value of $|\beta_{\rm crit}|$, is $4.3467$ for SLy and lies between $4.3466$ and $4.3471$
for the three vMIT sets. This agrees with the critical couplings between $-4.348$ and $-4.343$ that
Altaha Motahar \textit{et al.}~\cite{AltahaMotahar:2017ijw} found for thirteen of their fourteen
equations of state, among them SLy and two of pure quark matter. The shift in mass grows from A1 to A3,
with increasing vector coupling and decreasing bag constant; because $G_V$ and $B$ change together
along A1--A3, these three sets do not separate the effects of the two parameters. Much of the
shift follows the mass scale of each equation of state. Relative to the GR maximum mass, the onset
lies at $M_{\rm on}/M_{\rm max}=0.838$ for SLy and at $0.888$, $0.879$ and $0.872$ for A1, A2 and
A3, so a higher onset mass alone does not identify the composition.

At onset the compactness $C=GM/(Rc^2)$ is nearly the same for the three vMIT sets,
$C\simeq0.249$--$0.250$, compared with $C\simeq0.222$ for SLy (Table~\ref{tab:onset}). Within the
self-bound family the heavier onset of the stiffer sets therefore reflects their larger radii, and
for the equations of state considered here a self-bound star needs both more mass and a higher
compactness than the SLy star. Altaha Motahar \textit{et al.}~\cite{AltahaMotahar:2017ijw}
found the same trend for two other quark-matter equations of state, whose scalar charge at
$\beta_0=-4.5$ and $-4.8$ is shifted to higher compactness than that of the hadronic stars. The
different weight of the pressure in the trace $\varepsilon-3p$ that sources the scalar field
(Sec.~\ref{sec:onset_theory}) may contribute to this difference; a quantitative analysis is left
for future work.

Away from the threshold the windows widen in both directions while keeping their order. At
$\beta_0=-4.8$ the lower edge moves from $1.334\,M_\odot$ for SLy to $1.428$, $1.548$ and
$1.675\,M_\odot$ for A1, A2 and A3 (Table~\ref{tab:windows}), a shift of $0.09$, $0.21$ and
$0.34\,M_\odot$; at $\beta_0=-5.4$ the shift is $0.03$, $0.13$ and $0.23\,M_\odot$. For a pulsar
tested at a given coupling, these shifts of $M_{\rm low}$, rather than the difference of the onset
masses $M_{\rm on}$, are the relevant measure. A canonical $1.4\,M_\odot$ GR star, for example, is
unstable to scalarization for $\beta_0<-4.667$ if it is described by SLy, but only for
$\beta_0<-4.849$, $-5.056$ and $-5.279$ if it is described by A1, A2 and A3 (Table~\ref{tab:onset}).
At the upper end, the vMIT windows reach the GR maximum mass from $\beta_0\approx-5.10$ (A1),
$-5.20$ (A2) and $-5.28$ (A3) onwards, whereas the SLy window stays below it over the whole range
considered; at $\beta_0=-5.4$ its upper edge is $2.013\,M_\odot$, compared with
$M_{\rm max}=2.049\,M_\odot$.

Figure~\ref{fig:windows} also shows the measured masses of eight pulsars
\cite{Saffer:2025lower,Antoniadis:2012relativistic,MataSanchez:2020psr,Liu:2020revisit,Guo:2021psr,Miao:2026improved,Kramer:2021strongfield,Fonseca:2021refined},
and where they fall relative to the windows depends strongly on the equation of state. At
$\beta_0=-4.6$, six of the eight central masses lie inside the SLy window, but only one, that of
PSR~J0740$+$6620, lies inside the A3 window, while the 68\% interval of PSR~J2222$-$0137
($1.831\pm0.010\,M_\odot$) straddles the A3 lower edge at $1.837\,M_\odot$. The double-pulsar
component PSR~J0737$-$3039A ($1.338\,M_\odot$) enters the SLy, A1 and A2 windows at $\beta_0=-4.79$,
$-4.96$ and $-5.18$, respectively, but stays outside the A3 window down to $\beta_0=-5.4$, where
the lower edge has come down to $1.345\,M_\odot$.

This comparison has limits. A pulsar inside a window means only that the GR star of that mass is
unstable to scalarization if it is described by the corresponding equation of state; this is not
by itself a constraint on $\beta_0$, since the size of the charge at $\alpha_0\neq0$ follows only
from the nonlinear solutions of Sec.~\ref{sec:charge}. Moreover, six of the eight masses were
inferred from relativistic timing effects interpreted within GR
\cite{Saffer:2025lower,Antoniadis:2012relativistic,MataSanchez:2020psr,Liu:2020revisit,Guo:2021psr,Miao:2026improved,Kramer:2021strongfield,Fonseca:2021refined},
and these inferences would themselves change for a scalarized system. Most of the range of
$\beta_0$ shown also lies below the bound obtained from binary-pulsar timing with hadronic
equations of state \cite{Freire:2012relativistic,Antoniadis:2013massive,Shao:2017constraining,Zhao:2022closing}.
We include this range because our aim is to examine how that bound depends on the assumption that
pulsars are ordinary neutron stars.

\begin{table*}[t]
  \caption{Onset of scalarization ($\alpha_0=0$) and related quantities. $|\beta_{\rm crit,min}|$
  is the smallest $|\beta_{\rm crit}|$ along the GR sequence, attained by the star of mass
  $M_{\rm on}$ and compactness $C_{\rm on}=GM_{\rm on}/(R_{\rm on}c^2)$; $\beta_{\rm crit}(1.4)$
  is the critical coupling of a $1.4\,M_\odot$ star; $M_{\rm max}$ and $R(M_{\rm max})$ are the
  GR maximum mass and the radius there; $\beta_0^{\rm top}$ is the coupling from which the
  window extends to $M_{\rm max}$ (determined on a grid of step 0.01; for SLy this does not
  happen for $\beta_0\ge-5.40$). The last column gives $|\alpha_A|$ of a star with the mass of
  PSR~J0737$-$3039A, $m_A=1.338185\,M_\odot$ \cite{Kramer:2021strongfield}, for $\beta_0=-4.8$ and $\alpha_0=-10^{-3}$.}
  \label{tab:onset}
  \begin{ruledtabular}
  \begin{tabular}{lcccccccc}
  EOS & $|\beta_{\rm crit,min}|$ & $M_{\rm on}\,[M_\odot]$ & $C_{\rm on}$ & $\beta_{\rm crit}(1.4)$
      & $M_{\rm max}\,[M_\odot]$ & $R(M_{\rm max})\,[\mathrm{km}]$ & $\beta_0^{\rm top}$ & $|\alpha_A|$ \\
  \hline
  SLy & 4.3467 & 1.717 & 0.222 & $-4.667$ & 2.049 & 9.99  & ---       & 0.113   \\
  A1  & 4.3471 & 1.919 & 0.249 & $-4.849$ & 2.162 & 10.91 & $-5.10$   & 0.0209  \\
  A2  & 4.3468 & 2.089 & 0.249 & $-5.056$ & 2.377 & 11.86 & $-5.20$   & 0.00971 \\
  A3  & 4.3466 & 2.267 & 0.250 & $-5.279$ & 2.600 & 12.87 & $-5.28$   & 0.00647 \\
  \end{tabular}
  \end{ruledtabular}
\end{table*}

\begin{table*}[t]
  \caption{Edges $[M_{\rm low},M_{\rm top}]$ of the scalar-instability windows of GR stars for $\alpha_0=0$, in
  units of $M_\odot$; both edges are GR masses. Upper edges marked $\dagger$ are the GR maximum
  mass, where the window reaches the end of the radially stable GR sequence; all other edges are
  zero modes of Eq.~(\ref{eq:linear}).}
  \label{tab:windows}
  \begin{ruledtabular}
  \begin{tabular}{ccccc}
  $\beta_0$ & SLy & A1 & A2 & A3 \\
  \hline
  $-4.4$ & [1.598, 1.818] & [1.771, 2.035] & [1.923, 2.219] & [2.085, 2.413] \\
  $-4.6$ & [1.439, 1.910] & [1.565, 2.124] & [1.697, 2.323] & [1.837, 2.530] \\
  $-4.8$ & [1.334, 1.953] & [1.428, 2.152] & [1.548, 2.359] & [1.675, 2.573] \\
  $-5.0$ & [1.249, 1.980] & [1.320, 2.162] & [1.429, 2.373] & [1.546, 2.592] \\
  $-5.2$ & [1.178, 1.999] & [1.228, 2.162]\rlap{$^\dagger$} & [1.330, 2.377]\rlap{$^\dagger$} & [1.438, 2.599] \\
  $-5.4$ & [1.115, 2.013] & [1.149, 2.162]\rlap{$^\dagger$} & [1.244, 2.377]\rlap{$^\dagger$} & [1.345, 2.600]\rlap{$^\dagger$} \\
  \end{tabular}
  \end{ruledtabular}
\end{table*}
\subsection{Scalar charge}
\label{sec:charge}

\begin{figure*}[t]
  \centering
  \includegraphics[width=\textwidth]{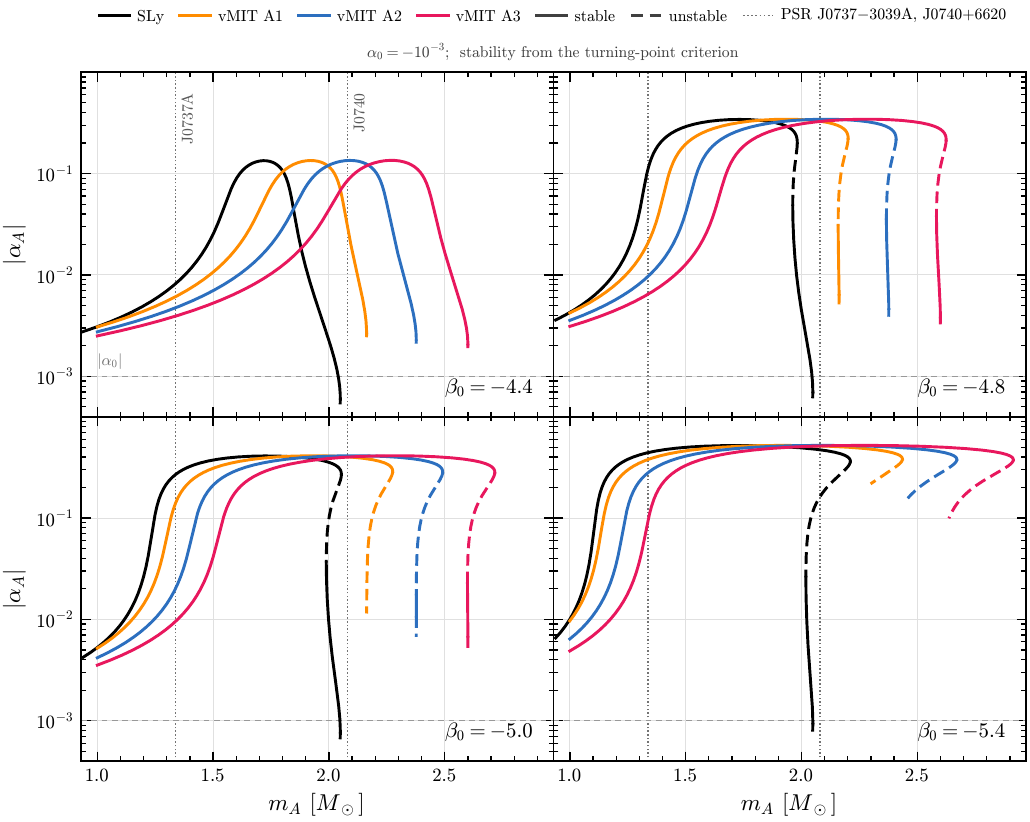}
  \caption{Scalar charge $|\alpha_A|$ as a function of the mass $m_A$ for
  $\alpha_0=-10^{-3}$ and $\beta_0=-4.4$, $-4.8$, $-5.0$ and $-5.4$ (panels), for SLy (black) and
  the vMIT sets A1 (orange), A2 (blue) and A3 (crimson). Solid curves are stable and dashed curves
  unstable stars according to the turning-point criterion. The grey dashed line marks $|\alpha_0|$.
  Dotted vertical lines give the masses of PSR~J0737$-$3039A ($1.338\,M_\odot$) and
  PSR~J0740$+$6620 ($2.08\,M_\odot$), both inferred within GR. Curves without a turning point end at the
  largest central pressure computed. The nearly vertical solid segments near the GR maximum mass
  are the stable stretches described in Sec.~\ref{sec:mr}.}
  \label{fig:alphaA}
\end{figure*}

With a small but nonzero $\alpha_0$ the sharp windows of Sec.~\ref{sec:onset} turn into smooth
transitions, and the scalar charge $\alpha_A$ of Eq.~(\ref{eq:alphaA}) measures how strongly a star
is scalarized. Figure~\ref{fig:alphaA} shows $|\alpha_A|$ as a function of the mass $m_A$ for
$\alpha_0=-10^{-3}$. For masses near $1.4\,M_\odot$ and moderate coupling, a self-bound star carries
a much smaller scalar charge than a hadronic one of the same mass. For a star with the mass of
PSR~J0737$-$3039A and $\beta_0=-4.8$, we find $|\alpha_A|=0.113$ for SLy, but only $0.0209$,
$0.0097$ and $0.0065$ for A1, A2 and A3 (Table~\ref{tab:onset}), so the A3 value is about 17 times
smaller than the SLy one. This star lies inside the SLy window but below the A3 window
(Sec.~\ref{sec:onset}). For A3 its charge therefore arises from the background coupling $\alpha_0$
acting on a star that is stable against scalarization, and the ratio depends on $\alpha_0$; for
$\alpha_0=-3\times10^{-3}$ it is about 8.

The suppression follows the shift of the onset found above. In every panel of
Fig.~\ref{fig:alphaA}, $|\alpha_A|$ stays small at low mass, a few times $|\alpha_0|$, before it
rises steeply over a narrow mass interval, and this rise moves to higher masses from SLy to A3. At
$1.4\,M_\odot$ and $\beta_0=-4.8$, for instance, $|\alpha_A|$ falls from $0.21$ for SLy to $0.056$,
$0.014$ and $0.0080$ for A1, A2 and A3. Well beyond the rise the differences become small; at
$1.8\,M_\odot$ and $\beta_0=-5.4$ we find $|\alpha_A|=0.52$, $0.52$, $0.50$ and $0.47$. At strong
coupling the equation of state thus matters mainly through where scalarization starts.

For heavy stars the ordering can reverse. At $2.0\,M_\odot$ and $\beta_0=-4.6$ the SLy star lies
above its window, whose upper edge is $1.910\,M_\odot$, and has $|\alpha_A|=0.0030$, whereas the A3
star lies inside its window and has $|\alpha_A|=0.21$. All fixed-mass comparisons in this paper
refer to the first rising segment of each sequence. Where a later stable segment exists at the same
mass (Sec.~\ref{sec:mr}), its charge can be very different. For SLy at $2.03\,M_\odot$ and
$\beta_0=-5.4$, $|\alpha_A|=0.485$ on the first segment but $0.0049$ on the later one, and the
turning-point criterion does not select between them (Sec.~\ref{sec:stability}).

At $\beta_0=-4.4$, just beyond the threshold, the charge reaches only $|\alpha_A|\approx0.1$ and
falls back at higher mass, because the window closes before the maximum mass is reached. For
stronger coupling the scalarized sequences end in a turning point of the mass, beyond which the
stars are unstable according to the turning-point criterion (dashed curves). Near the GR maximum
mass several sequences show a short stable stretch with small $|\alpha_A|$, which we discuss in
Sec.~\ref{sec:mr}.

The smaller charge has a direct consequence for binary-pulsar tests. In a binary with a white-dwarf
companion, whose charge is close to $\alpha_0$, the leading dipolar energy loss at fixed masses and
orbital parameters scales approximately with the square of the difference of the two charges \cite{Damour:1992tensormultiscalar,Damour:1996tensorscalar}. For the
star with the mass of PSR~J0737$-$3039A at $\beta_0=-4.8$, the factor $(\alpha_A-\alpha_0)^2$ is
about 400 times smaller for A3 than for SLy, so that a self-bound pulsar of this mass in such a
binary would be correspondingly harder to distinguish from GR by timing. We return to the
implications in Sec.~\ref{sec:discussion}.

\subsection{Mass and radius}
\label{sec:mr}

\begin{figure*}[t]
  \centering
  \includegraphics[width=\textwidth]{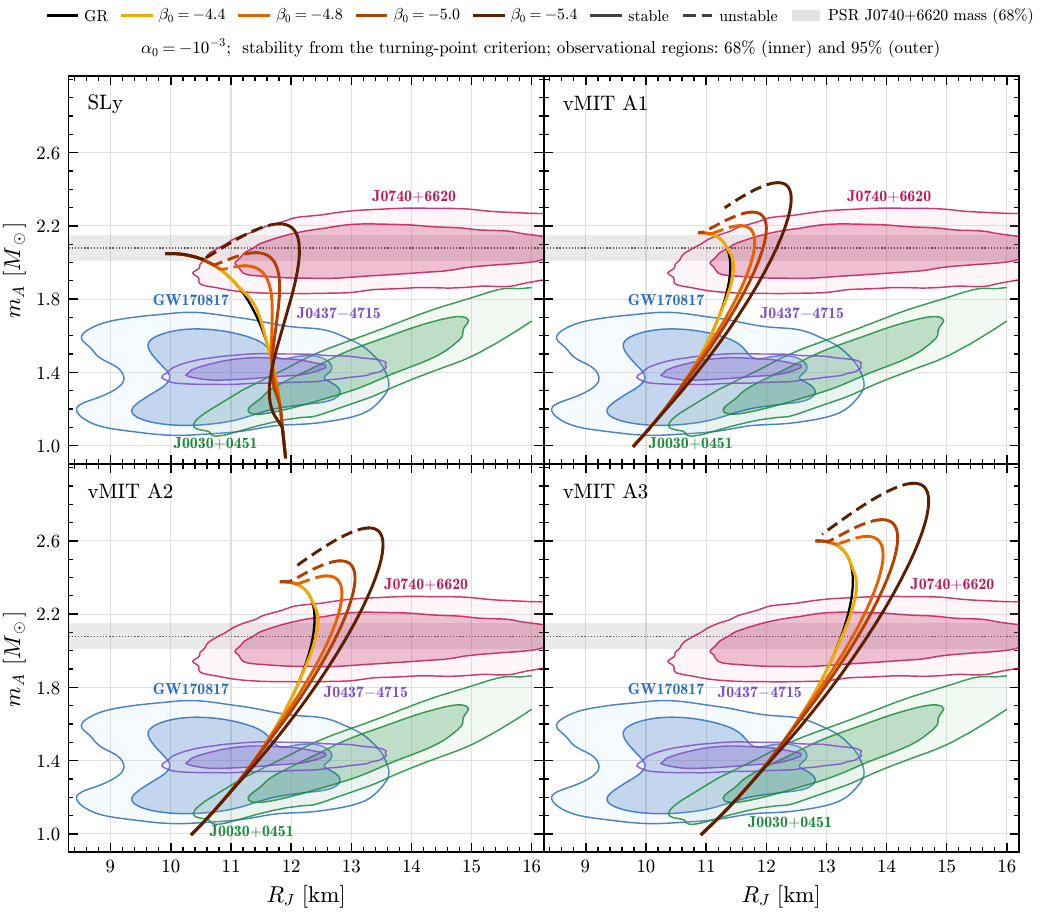}
  \caption{Mass $m_A$ (Einstein frame) against the physical radius $R_J$ for $\alpha_0=-10^{-3}$,
  one panel per equation of state. Black: GR; colours from amber to dark brown:
  $\beta_0=-4.4$, $-4.8$, $-5.0$ and $-5.4$. Solid curves are stable and dashed curves unstable
  stars according to the turning-point criterion. Shaded regions show the 68\% (inner) and 95\%
  (outer) credible regions from NICER for PSR~J0030$+$0451 (green) \cite{Miller:2019psr}, PSR~J0437$-$4715 (violet) \cite{Choudhury:2024nicer} and
  PSR~J0740$+$6620 (crimson) \cite{Miller:2021radius}, and from GW170817 (blue) \cite{Abbott:2018gw170817}; they were obtained with neutron-star priors. The regions are
  kernel-density estimates of the posterior distributions in the mass--radius plane, with levels
  enclosing 68\% and 95\% of the estimated probability; for PSR~J0740$+$6620 the NICER and
  XMM-Newton posterior is used.
  The grey band is the 68\% interval of the timing mass of PSR~J0740$+$6620 \cite{Fonseca:2021refined}, inferred within GR.}
  \label{fig:mr}
\end{figure*}

Figure~\ref{fig:mr} shows the mass--radius relations for $\alpha_0=-10^{-3}$, with the
Einstein-frame mass $m_A$ plotted against the physical radius $R_J$ (Sec.~\ref{sec:slowrot}). At low
mass every sequence follows the GR curve and leaves it at the mass where scalarization sets in,
which, in line with Sec.~\ref{sec:onset}, is higher for the self-bound stars than for SLy. Well
above that point the scalarized stars are larger than GR stars of the same mass; at $1.8\,M_\odot$
and $\beta_0=-5.4$ the radius exceeds the GR value by $0.73$\,km for SLy and by $0.40$, $0.30$ and
$0.23$\,km for A1, A2 and A3. Close to the onset the change of radius is small and need not be
positive: a $1.4\,M_\odot$ SLy star at $\beta_0=-5.4$ is $0.05$\,km smaller than its GR counterpart.

Scalarization also changes the maximum mass. For strong coupling the scalarized stars reach larger
masses than in GR. Among the sequences with $\alpha_0=-10^{-3}$ the largest configuration is the A3
star at the maximum of the $\beta_0=-5.4$ sequence, with $m_A=2.915\,M_\odot$ and $R_J=14.45$\,km,
compared with $2.600\,M_\odot$ and $12.87$\,km for the most massive A3 star in GR
(Table~\ref{tab:mmax}); for $\alpha_0=-3\times10^{-3}$ this maximum rises to $2.922\,M_\odot$. At
moderate coupling the two kinds of star behave differently. At $\beta_0=-4.8$ the scalarized
sequences of all three vMIT sets rise above their GR maximum, to $2.202$, $2.409$ and
$2.625\,M_\odot$ for A1, A2 and A3, against $2.162$, $2.377$ and $2.600\,M_\odot$ in GR. The SLy
sequence, in contrast, turns over at $1.982\,M_\odot$, below its GR maximum of $2.049\,M_\odot$, and
only for $\beta_0\le-5.0$ does the scalarized SLy maximum exceed the GR value ($2.054\,M_\odot$ at
$\beta_0=-5.0$). Altaha Motahar \textit{et al.}~\cite{AltahaMotahar:2017ijw} found a similar
difference at $\alpha_0=0$ and $\beta_0=-4.5$, where only their quark-matter and one hybrid
equation of state gave scalarized maximum masses slightly above the GR value. At $\beta_0=-4.4$,
just beyond the threshold, no sequence develops a maximum of its own. The scalarized stars return
close to the GR branch before the maximum mass is reached, and the single maximum of each sequence
lies within $3\times10^{-5}\,M_\odot$ of the GR maximum.

Beyond the first maximum of a scalarized sequence the stars are unstable according to the
turning-point criterion of Sec.~\ref{sec:stability} (dashed curves). Some sequences then pass
through a mass minimum and rise to a second maximum, so that a short stable stretch appears below
it. For $\alpha_0=-10^{-3}$ and among the sampled couplings, this stretch is present in the SLy
sequences from $\beta_0=-4.8$ to $-5.4$, in the A1 sequences from $-4.6$ to $-4.9$, and in the A2
and A3 sequences from $-4.8$ to $-5.0$; the other sequences have a single maximum. In these
sequences the second maximum lies within $4\times10^{-4}\,M_\odot$ of the GR maximum mass of the
respective equation of state. The stretch starts at a central pressure above the upper edge of the
window, where the GR star with the same central pressure is itself stable against scalar
perturbations and radially stable, and for small $\alpha_0$ these stars differ only slightly from
GR stars of the same central pressure. We therefore interpret them as the continuation of the GR
branch rather than as a new family of scalarized stars. The range depends on $\alpha_0$: for
$\alpha_0=-10^{-4}$ the stretch also appears in SLy at $\beta_0=-4.6$ and extends to
$\beta_0=-5.0$, $-5.1$ and $-5.2$ for A1, A2 and A3.

The observational regions shown in Fig.~\ref{fig:mr} discriminate only weakly between the
models. All sequences, in GR and for every coupling shown, pass through the 95\% regions inferred
from the NICER observation of PSR~J0437$-$4715 and from GW170817
\cite{Choudhury:2024nicer,Abbott:2018gw170817}. For PSR~J0030$+$0451 \cite{Miller:2019psr} this
holds for SLy and A3, which also cross the 68\% region, and for A2, which reaches only the 95\%
region, whereas the A1 sequences, with $R_J=10.74$--$10.85$\,km at $1.4\,M_\odot$, lie outside
both. For $\beta_0\ge-4.8$ the self-bound stars near $1.4\,M_\odot$ are still close to GR
(Sec.~\ref{sec:charge}). The NICER and GW170817 regions were obtained with priors appropriate to
neutron stars and are shown here on self-bound sequences for orientation only.

The vMIT sequences exceed the central timing mass of PSR~J0740$+$6620, $2.08\,M_\odot$
\cite{Fonseca:2021refined}, in GR and for all couplings shown. SLy reaches $2.049\,M_\odot$ in GR,
inside the 68\% interval $2.01$--$2.15\,M_\odot$ but below its central value. At $\beta_0=-4.8$ its
first scalarized maximum, $1.982\,M_\odot$, lies below the interval, although the later stable
stretch of this sequence reaches $2.049\,M_\odot$, whereas for $\beta_0\le-5.0$ the scalarized
maxima lie inside or above it. This timing mass was itself inferred within GR.

\begin{table*}[t]
  \caption{Maximum mass $m_A$ (in $M_\odot$) and radius $R_J$ (in km) of the scalarized sequences
  for $\alpha_0=-10^{-3}$, compared with GR. Each entry is the first maximum along the
  sequence. For $\beta_0=-4.4$ (not listed) each sequence has a single maximum, within
$3\times10^{-5}\,M_\odot$ of the GR value.}
  \label{tab:mmax}
  \begin{ruledtabular}
  \begin{tabular}{lcccc}
  EOS & GR & $\beta_0=-4.8$ & $\beta_0=-5.0$ & $\beta_0=-5.4$ \\
  \hline
  SLy & 2.049 / 9.99 & 1.982 / 11.23 & 2.054 / 11.41 & 2.211 / 11.81 \\
  A1  & 2.162 / 10.91 & 2.202 / 11.57 & 2.275 / 11.77 & 2.436 / 12.19 \\
  A2  & 2.377 / 11.86 & 2.409 / 12.59 & 2.491 / 12.82 & 2.671 / 13.30 \\
  A3  & 2.600 / 12.87 & 2.625 / 13.67 & 2.716 / 13.93 & 2.915 / 14.45 \\
  \end{tabular}
  \end{ruledtabular}
\end{table*}
\subsection{Slow rotation: moment of inertia}
\label{sec:inertia}

\begin{figure*}[t]
  \centering
  \includegraphics[width=\textwidth]{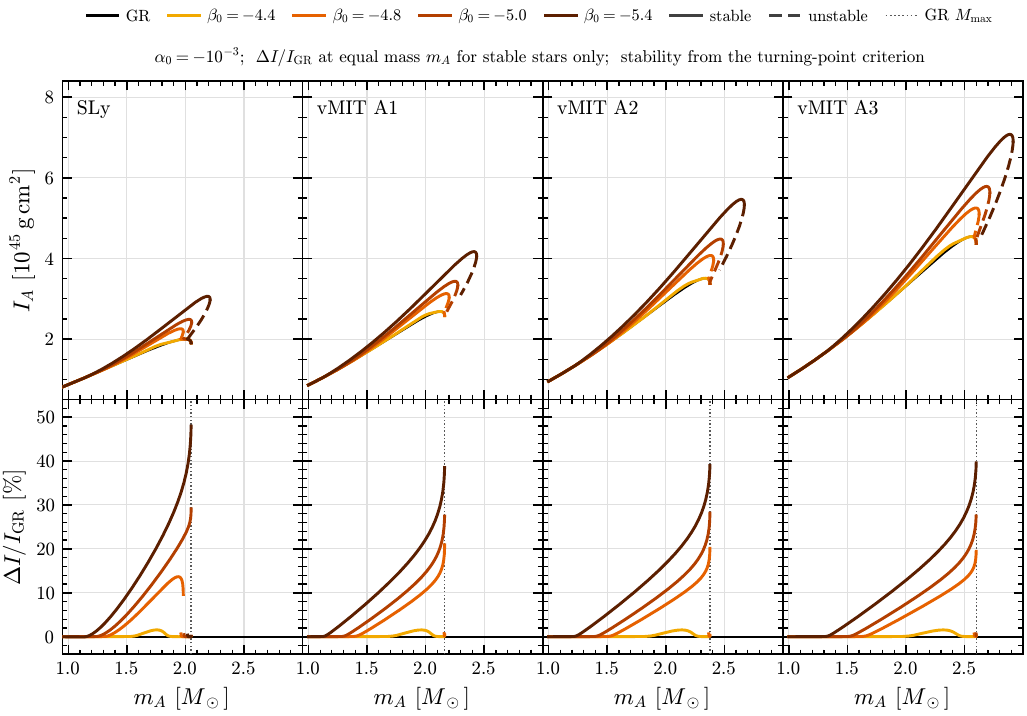}
  \caption{Top row: moment of inertia $I_A$ as a function of the mass $m_A$ for
  $\alpha_0=-10^{-3}$, one column per equation of state. Black: GR; colours from amber to dark
  brown: $\beta_0=-4.4$, $-4.8$, $-5.0$ and $-5.4$. Solid curves are stable and dashed curves
  unstable stars according to the turning-point criterion. Bottom row: relative deviation
  $\Delta I/I_{\rm GR}=I_A/I_{\rm GR}-1$ at equal mass, for stable stars only. The dotted vertical
  line marks the GR maximum mass, beyond which no GR star of equal mass exists; the steep rise of
  the curves that reach it reflects mainly the decrease of $I_{\rm GR}$ near the GR maximum mass. Where a sequence has a short stable stretch below the GR
  maximum mass (Sec.~\ref{sec:mr}), it appears as a second solid segment. Deviations below $0.1\%$, not resolved here, are given in
  Sec.~\ref{sec:inertia} and Sec.~\ref{sec:discussion}.}
  \label{fig:inertia}
\end{figure*}

Figure~\ref{fig:inertia} shows the moment of inertia $I_A$ of Eq.~(\ref{eq:IA}) as a function
of $m_A$ (top row), together with its relative deviation from GR at equal mass,
$\Delta I/I_{\rm GR}$ (bottom row). At the masses quoted below, scalarization increases the moment
of inertia, and the increase grows with $|\beta_0|$. As for the scalar charge, the increase is much
weaker for self-bound stars. At $1.8\,M_\odot$ and $\beta_0=-5.4$, $I_A$ exceeds the GR value by
23\% for SLy, but by 15\%, 12\% and 8.7\% for A1, A2 and A3. At $1.4\,M_\odot$ and the same
coupling the increase is 5.8\%, 5.4\%, 3.1\% and 1.1\%. At $1.8\,M_\odot$ the four inertia shifts
thus differ by a factor of 2.6, although the scalar charges agree to within 10\%
(Sec.~\ref{sec:charge}). Nor does the increase simply follow the radius: the $1.4\,M_\odot$ SLy
star at $\beta_0=-5.4$ has a moment of inertia $5.8\%$ above GR although its radius is $0.05$\,km
smaller (Sec.~\ref{sec:mr}).

The suppression is strongest at moderate coupling, where the onset shift of
Sec.~\ref{sec:onset} keeps the self-bound stars close to GR. At $\beta_0=-4.8$ a
$1.4\,M_\odot$ SLy star has a moment of inertia $0.99\%$ above GR, whereas the corresponding A1, A2
and A3 stars deviate by only $0.096\%$, $0.0055\%$ and $0.0017\%$; at $1.8\,M_\odot$ the
deviations are 11\%, 6.5\%, 4.0\% and 1.9\%. At this coupling the moment of inertia follows the
same ordering as the scalar charge: the later scalarization sets in, the smaller its imprint on a
star of given mass. The ordering does not hold in general. At the mass of PSR~J0737$-$3039A and
$\beta_0=-5.4$, A1 has a smaller charge than SLy, $0.379$ against $0.442$, but a larger inertia
shift, $4.1\%$ against $3.8\%$ (Sec.~\ref{sec:discussion}). For $\beta_0=-4.4$ the deviation stays
small throughout, with a maximum of about 1.6\% that is nearly the same for all four equations of
state.

The bottom row compares stars of equal $m_A$, and only stable stars below the GR maximum mass
(dotted line), beyond which no GR star of the same mass exists. A curve therefore ends at the first
maximum of the scalarized sequence or at the GR maximum mass, and where the short stable stretch of
Sec.~\ref{sec:mr} exists it contributes a second segment, as for SLy at $\beta_0=-4.8$ between
$1.962$ and $2.049\,M_\odot$.

The steep rise of $\Delta I/I_{\rm GR}$ in the curves that reach the GR maximum mass comes mainly
from the denominator. In GR the moment of inertia reaches its largest value slightly below the
maximum mass and decreases towards it. For SLy at $\beta_0=-5.4$, between the maximum of
$I_{\rm GR}$ near $2.00\,M_\odot$ and the GR maximum mass, $I_{\rm GR}$ falls from $2.00$ to
$1.90\times10^{45}\,\mathrm{g\,cm^2}$ while $I_A$ rises from $2.73$ to
$2.84\times10^{45}\,\mathrm{g\,cm^2}$. At $\beta_0=-5.0$, between $2.04\,M_\odot$ and the GR maximum
mass, $I_A$ falls slightly, from $2.49$ to $2.47\times10^{45}\,\mathrm{g\,cm^2}$, but $I_{\rm GR}$
falls faster, from $1.97$ to $1.90\times10^{45}\,\mathrm{g\,cm^2}$, and the relative excess still
grows from $26\%$ to $30\%$. For this reason we characterize the effect by its value at fixed masses
rather than by the largest deviation along a curve. Whether differences of the size found here can
be resolved depends on the precision with which the moment of inertia of PSR~J0737$-$3039A will
eventually be measured \cite{Lattimer:2005constraininga,Bejger:2005constraints}, a point we return
to in Sec.~\ref{sec:discussion}.

\section{Discussion}
\label{sec:discussion}

The main constraints on spontaneous scalarization come from binary pulsars
\cite{Freire:2012relativistic,Antoniadis:2013massive,Shao:2017constraining,Zhao:2022closing}. A
scalarized pulsar carries a scalar charge, and if its companion carries a different charge the
binary loses energy through dipolar scalar radiation in addition to the quadrupolar gravitational
radiation of GR. The orbital decay observed in pulsar--white-dwarf systems agrees with GR, and
turning this agreement into a limit on $\beta_0$ requires the charge $\alpha_A$ of the pulsar as a
function of its mass. This function depends on the equation of state, and the published bounds
were derived for hadronic matter. We therefore compare the scalar charges predicted at the measured
pulsar masses when the stars are described by SLy or by one of the three vMIT sets.

Whether the GR star with the mass of a given pulsar is unstable to scalarization depends on the
equation of state. A self-bound star described by one of the three vMIT sets needs both a higher
mass and a higher compactness than a SLy star to become unstable to scalarization
(Sec.~\ref{sec:onset}), and for the same coupling its window opens at larger masses. A
$1.4\,M_\odot$ GR star is unstable to scalarization from $\beta_0=-4.67$ if it is described by SLy,
but only from $\beta_0=-5.28$ if it is described by A3 (Table~\ref{tab:onset}). The mass of
PSR~J1738$+$0333, $1.47\,M_\odot$, is obtained from optical spectroscopy of its white-dwarf companion
combined with the mass ratio from timing, without a fit of relativistic timing effects
\cite{Antoniadis:2012relativistic}. This pulsar lies inside the SLy window at $\beta_0=-4.6$ but
inside the A3 window only for $\beta_0<-5.14$, and the double pulsar PSR~J0737$-$3039A remains
outside the A3 window even at $\beta_0=-5.4$. Outside its window the GR star is stable against
scalarization in the sense of Sec.~\ref{sec:onset_theory}, but for $\alpha_0\neq0$ the star still
carries a charge, and that charge need not be small. For A3 at the mass of PSR~J0737$-$3039A,
$\beta_0=-5.4$ and $\alpha_0=-10^{-3}$ we find $|\alpha_A|=0.096$, about a hundred times
$|\alpha_0|$. A pulsar as massive as PSR~J0348$+$0432 ($1.81\,M_\odot$), in contrast, already lies
inside the windows of all four equations of state at $\beta_0=-4.8$.

The charge also depends on the composition (Sec.~\ref{sec:charge}). If PSR~J0737$-$3039A were
described by A3, its charge at $\beta_0=-4.8$ and $\alpha_0=-10^{-3}$ would be $|\alpha_A|=0.0065$,
for a star whose GR counterpart lies below the A3 window, compared with $0.113$ for SLy. At fixed
masses and orbital parameters, the leading dipolar energy loss of a pulsar--white-dwarf binary
scales approximately with the square of the difference between the charges of the two bodies, and
the charge of a weakly self-gravitating white dwarf is close to $\alpha_0$
\cite{Damour:1992tensormultiscalar,Damour:1996tensorscalar}. If a star of this mass were in such a
binary, the factor $(\alpha_A-\alpha_0)^2$ that controls the dipolar energy loss would be smaller by
a factor of about 400 for the self-bound star than for the neutron star. For a mass that lies
inside the windows of both equations of state the difference is moderate: at $1.8\,M_\odot$ and
$\beta_0=-4.8$ the charges are $0.34$ for SLy and $0.22$ for A3, and at $\beta_0=-5.4$ they differ
by less than ten per cent. These are comparisons of isolated-star charges for a hypothetical
pulsar--white-dwarf binary. In a double neutron star system the dipolar term depends on the
difference of two comparable charges, and the ordering can change. With the GR-inferred masses of
the double pulsar, $1.338$ and $1.249\,M_\odot$ \cite{Kramer:2021strongfield}, and both components
described by the same equation of state, the charge difference at $\beta_0=-5.4$ and
$\alpha_0=-10^{-3}$ is $0.064$ for SLy but $0.155$ for A2.

For a pulsar near $1.4\,M_\odot$ with a white-dwarf companion, the dipolar signal depends on the
pulsar only through $(\alpha_A-\alpha_0)^2$, and the smaller charge of a self-bound star reduces it.
The larger $M_{\rm low}(\beta_0)$ of the vMIT sets is the likely origin of the smaller charge, not a
separate contribution. Whether a given pulsar can constrain $\beta_0$ in this range depends first
on where its mass lies relative to the lower edge of the window of the assumed equation of state,
and for the vMIT sets considered here this edge lies $0.09$--$0.34\,M_\odot$ above that of SLy at
$\beta_0=-4.8$ and $0.03$--$0.23\,M_\odot$ above it at $\beta_0=-5.4$ (Table~\ref{tab:windows}). For
heavy pulsars the comparison depends on the mass and the coupling, and the charge of the self-bound
star can be the larger one (Sec.~\ref{sec:charge}).

A bound on $\beta_0$ derived from a pulsar under a hadronic equation of state therefore cannot be
carried over to a self-bound interpretation of the same object without recomputing the charges.
Whether the resulting bound is weaker or stronger requires a timing analysis that we have not
carried out. Such an analysis would also have to specify the branch where two segments classified
as stable coexist at the same mass, since the charge of a pulsar is then not fixed by its mass
alone (Sec.~\ref{sec:charge}).

The moment of inertia of PSR~J0737$-$3039A is a further observable. Relativistic spin--orbit
coupling in the double pulsar may allow its measurement with an accuracy of about ten per cent
\cite{Lattimer:2005constraininga,Bejger:2005constraints}. At its measured mass, $1.338\,M_\odot$, and
$\alpha_0=-10^{-3}$, the increase of $I_A$ over GR is $0.18\%$, $0.013\%$, $0.0026\%$ and $0.0011\%$
for SLy, A1, A2 and A3 at $\beta_0=-4.8$, and $3.8\%$, $4.1\%$, $1.9\%$ and $0.20\%$ at
$\beta_0=-5.4$. These values are smaller than those at $1.4\,M_\odot$ (Sec.~\ref{sec:inertia}), for
A3 at $\beta_0=-5.4$ by a factor of more than five, and at this mass A1 deviates slightly more than
SLy. All of them lie below the expected accuracy, so that even if this pulsar were scalarized, its
moment of inertia would differ from the GR value by less than the measurement could resolve. How a
measurement would constrain the equation of state and the coupling jointly, given the degeneracy
between them, is beyond the scope of this comparison.

The light compact object in HESS~J1731$-$347 \cite{Doroshenko:2022strangely}, which has been
discussed as a quark-star candidate \cite{Horvath:2023light,DiClemente:2024compact,Ju:2025hess},
lies below the masses at which scalarization sets in. Its mass, about $0.77\,M_\odot$
\cite{Doroshenko:2022strangely}, is below the lower edges of the windows of all four equations of
state for $\beta_0\ge-5.4$, the lowest of which is $1.115\,M_\odot$ for SLy
(Table~\ref{tab:windows}). Whether it is described by SLy or by one of the vMIT sets, such an
object is therefore stable against scalarization for these couplings; for $\alpha_0\neq0$ its
charge arises from the background coupling, and we have not computed it at this mass.

The comparisons in this section use isolated-star charges at fixed, GR-inferred masses and do not
amount to bounds on $\beta_0$. Quantitative bounds require a timing analysis of each system with
the full set of strong-field parameters
\cite{Damour:1992strongfield,Damour:1996tensorscalar,Freire:2024gravity}, in which the pulsar masses
must be fitted together with the scalar couplings, since six of the eight masses used here were
inferred within GR
\cite{Saffer:2025lower,Antoniadis:2012relativistic,MataSanchez:2020psr,Liu:2020revisit,Guo:2021psr,Miao:2026improved,Kramer:2021strongfield,Fonseca:2021refined}.
The size of the shift in the onset mass also depends on the vMIT parameters, and the values quoted
above refer to the three sets with $X_V=1$ and no vector self-interaction studied here.
\section{Conclusions}
\label{sec:conclusions}

We have studied spontaneous scalarization and slow rotation of self-bound quark stars described
by the vector MIT bag model in the scalar--tensor theory of Damour and Esposito-Far\`ese, and
compared them with neutron stars described by the SLy equation of state. For three parameter sets
of the vMIT model we determined the onset of scalarization, the windows in mass where GR stars are
unstable to it, the scalar charge, the mass--radius relations and, to first order in the angular
velocity, the moment of inertia.

The coupling at which scalarization first becomes possible is almost the same for all four
equations of state, $\beta_0\simeq-4.347$. The mass at which it sets in, however, increases from
$1.72\,M_\odot$ for SLy to $1.92$, $2.09$ and $2.27\,M_\odot$ for the sets A1, A2 and A3, and the
self-bound stars also need a higher compactness at onset, $C\simeq0.25$ against $0.22$ for SLy. As
a consequence, a canonical $1.4\,M_\odot$ GR star is unstable to scalarization for $\beta_0<-4.67$ if
it is described by SLy, but only for $\beta_0<-5.28$ if it is described by A3.

At moderate coupling a self-bound star with a mass near $1.4\,M_\odot$ is much less scalarized than a
neutron star of the same mass. For a star with the mass of PSR~J0737$-$3039A, $\beta_0=-4.8$ and
$\alpha_0=-10^{-3}$, the scalar charge of the A3 star, whose GR counterpart lies below the $\alpha_0=0$ window, is
about 17 times smaller than that of the SLy star, and at $1.4\,M_\odot$ the increase of the moment of inertia
over GR drops from $0.99\%$ for SLy to $0.0017\%$ for A3.

At strong coupling the charges of heavier stars can become similar. At $1.8\,M_\odot$ and
$\beta_0=-5.4$ the scalar charge lies between $0.47$ and $0.52$ for all four equations of state,
while the increase of the moment of inertia still ranges from $8.7\%$ for A3 to $23\%$ for SLy, and
near $2\,M_\odot$ the ordering of the charges can reverse. Scalarization also affects the two kinds
of star differently at the maximum mass. For $\alpha_0=-10^{-3}$ and $\beta_0\le-4.8$ the scalarized
vMIT sequences reach maximum masses above their GR values, up to $2.91\,M_\odot$ for A3 at
$\beta_0=-5.4$, whereas at $\beta_0=-4.8$ the scalarized SLy sequence turns over below the GR
maximum mass.

These results bear on the interpretation of the binary-pulsar tests of scalarization, which have so
far assumed hadronic equations of state. For a pulsar near $1.4\,M_\odot$ with a white-dwarf
companion, the smaller charge of a self-bound star, consistent with its later onset, weakens the
dipolar signal. A bound on $\beta_0$ derived for neutron stars therefore cannot be transferred
directly to a quark-star interpretation of the same object; the charges must be recomputed for the
assumed composition. For heavy pulsars the effect of the composition depends on the mass and the
coupling. A measurement of the moment of inertia of PSR~J0737$-$3039A with an accuracy of about ten
per cent would not resolve the deviations expected at its mass for either composition, which are
at most $4.1\%$ for $\alpha_0=-10^{-3}$.

Our analysis treats rotation to first order in the angular velocity, assigns stability with the
turning-point criterion, and covers three vMIT parameter sets with a universal vector coupling and
no vector self-interaction. It does not include a timing analysis of individual systems. The work
can be extended by such an analysis for pulsar--white-dwarf binaries with self-bound equations of
state, by a study of radial stability through the oscillation spectrum, and by the treatment of
rapidly rotating configurations.

\begin{acknowledgments}
This work was supported by the Deanship of Scientific Research, Vice Presidency for Graduate Studies and Scientific Research, King Faisal University, Saudi Arabia (Funding Grant No. KFU267169). 
\end{acknowledgments}

\section*{Data availability}
The data supporting this study are not publicly available. They can be obtained from the authors
upon reasonable request.

\section*{Declaration of Competing Interest}
We wish to confirm that there are no known conflicts of interest associated with this publication
and that there has been no significant financial support for this work that could have influenced
its outcome.

\bibliography{vmit_def}

\end{document}